\documentclass[letter]{aa}     

\usepackage{graphicx}
\usepackage{txfonts}
\usepackage{lipsum}
\usepackage{subcaption}         
\usepackage{lscape}             
\usepackage{placeins}           
\usepackage{orcidlink}                

\begin{document}

   \title{Quasiperiodic Magnetic Reconnection Causing Quasiperiodic Pulsations of Solar Flares}

   \subtitle{}

%
%
%

   \author{Fanpeng Shi\inst{1,2}\orcidlink{0000-0003-0779-3712}
        \and Jiayi Liu\inst{1,2}\orcidlink{0000-0002-7290-0863}
        \and Xin Cheng\inst{1,2}\orcidlink{0000-0003-2837-7136}\corrauth{xincheng@nju.edu.cn}
        \and Alexander Warmuth\inst{3}\orcidlink{0000-0003-1439-3610}
        \and Yulei Wang\inst{4}\orcidlink{0000-0001-9863-5917}
        \and Fr\'ed\'eric Schuller\inst{3}\orcidlink{0000-0002-2609-1604}
        \and \\ Jake Mitchell\inst{3}\orcidlink{0000-0002-5493-1420}
        \and Song Tan\inst{3}\orcidlink{0000-0003-0317-0534}
        \and Changxue Chen\inst{5}\orcidlink{0000-0002-0562-1282}
        }

   \institute{School of Astronomy and Space Science, Nanjing University, Nanjing 210093, PR China
   \and Key Laboratory of Modern Astronomy and Astrophysics (Nanjing University), Ministry of Education, Nanjing 210093, PR China
   \and Leibniz-Institut für Astrophysik Potsdam (AIP), An der Sternwarte 16, 14482 Potsdam, Germany
   \and  Institute of Science and Technology for Deep Space Exploration, Suzhou Campus, Nanjing University, Suzhou 215163, PR China
   \and Key Laboratory of Dark Matter and Space Science, Purple Mountain Observatory, Chinese Academy of Sciences, Nanjing 210033, PR China}

   \date{Received September 30, 20XX}

 
  \abstract
   {Quasiperiodic pulsations (QPPs) of flares, manifested as oscillatory fluctuations in light curves, represent a ubiquitous feature of flare-associated energy release; however, the physical mechanisms responsible for their generation remain a subject of active debate.}
   {We seek evidence that quasiperiodic magnetic reconnection drives QPPs in flares.} 
   {We investigate a flare (SOL2024-10-15T18:33 M2.1) using extreme ultraviolet short exposure imaging data from the Extreme Ultraviolet Imager’s High Resolution Imager onboard the Solar Orbiter, which allows us to track changes in the flare ribbons at a temporal resolution of 2 s. Integrating with the photospheric vector data from the Helioseismic and Magnetic Imager onboard the Solar Dynamic Observatory, we further estimate the corresponding global reconnection rate.}
   {The reconnection rate shows a significant oscillation with a period of $\sim$25$\pm$11 s, almost coinciding in time with the QPPs detected in X-ray emissions provided by the STIX of Solar Orbiter and the GOES. Such a close correlation between the reconnection rate and QPPs of X-ray emissions provides strong evidence for magnetic reconnection that quasiperiodically accelerates electrons and thus produces QPPs.}
   {}


   \maketitle
\nolinenumbers 

\section{Introduction}  \label{sec:intro}
Solar flares are the most spectacular phenomena in the solar system, capable of releasing a huge amount of electromagnetic radiation in a short period of time \citep{Fletcher2011SSRv..159...19F}. The radiation almost covers the entire electromagnetic spectrum from $\mathrm{\gamma}$-ray to radio. Quasiperiodic pulsations (QPPs) in the light curves of radiation have attracted widespread attention due to their importance in understanding the mechanisms of energy release during flares and their application in the diagnosis of coronal parameters \citep{Zimovets2021SSRv..217...66Z}. Statistical studies have shown that QPPs exist not only in major flares \citep{Simoes2015SoPh..290.3625S,Cho2016ApJ...830..110C,Inglis2016ApJ...833..284I,Hayes2020ApJ...895...50H,Szaforz2025A&A...694A.251S} but also in small-scale coronal brightenings \citep{Lim2025A&A...698A..65L, Lim2025A&A...704A..58L}, a signature of  nanoflares \citep{Chitta2021A&A...647A.159C, Purkhart2022A&A...661A.149P,Shi2024A&A...686A.279S}, further indicating the ubiquity of QPPs, independent of spatial scales.

The origin of flare QPPs has primarily focused on two aspects: magnetohydrodynamic (MHD) waves in flare loops and magnetic reconnection. The main reason for the persistent debate over these two mechanisms stems from the limitations in observational spatiotemporal resolution. The flare loops can carry multiple eigen-modes, among which fast kink- and sausage-modes are the most likely to produce the observed QPPs \citep{Kolotkov2015A&A...574A..53K,Yuan2016ApJS..223...23Y,Yuan2016ApJS..223...24Y,Tian2016ApJ...823L..16T,Li2018A&A...617A..86L,Li2020SSRv..216..136L,Nakariakov2021SSRv..217...73N}. On the other hand, as proven by simulations, reconnection can proceed in a quasiperiodic manner, either driven spontaneously or modulated by external waves \citep{Craig1991ApJ...371L..41C,Chen2006SoPh..238..313C, McLaughlin2009A&A...493..227M,Murray2009A&A...494..329M, Thurgood2017ApJ...844....2T, Karampelas2022ApJ...925..195K, Kou2022NatCo..13.7680K, Schiavo2025ApJ...993..239S}, which naturally explains QPPs in the light curves of flares. However, the quasiperiodic reconnection is merely inferred based on indirect observations due to the insufficient capability to measure coronal magnetic fields at present. Pieces of evidence include periodic slipping motions of flare loops \citep{Li2015ApJ...804L...8L}, periodic chromospheric condensations \citep{Zhang2016ApJ...832...65Z,Ashfield2026NatAs..10...54A}, periodic reversals of current sheets \citep{Hong2019ApJ...874..146H, Xue2019ApJ...874L..27X}, repeated reconnection jets and/or plasmoids \citep{Li2022FrASS...932099L, Kumar2025ApJ...980..158K}, as well as quasiperiodic fast-mode propagating coronal wave trains \citep{Miao2021ApJ...908L..37M, Shen2022SoPh..297...20S, Wang2026ApJ..1001...80W}.

To quantify the magnetic reconnection process, the global magnetic reconnection rate is often invoked. It can be estimated from the rate of surface magnetic flux $\Phi$ swept by the flare ribbons \citep{Forbes2000JASTP..62.1499F},
\begin{equation}
	\frac{\textmd{d}\Phi}{\textmd{d}t}  =   \frac{\textmd{d}}{\textmd{d}t} \int B_z \textmd{d}a,
	\label{eq_rec_rate}
\end{equation}
where $\textmd{d}a$ is the newly brightened flare ribbons at each moment and $B_z$ is the normal component of the corresponding photospheric magnetic field. It is also shown that this rate is independent of magnetic topology \citep{Hesse2005ApJ...631.1227H}, and hence can be applied to different types of flares. Interestingly, a strong temporal correlation is observed between variations in the reconnection rate and the intensity of non-thermal hard X-ray (HXR) emissions  \citep{Qiu2004ApJ...604..900Q,Miklenic2007A&A...461..697M,Veronig2015SoPh..290.2923V,Cannon2023ApJ...950..144C}. Recently, it has even been found that the reconnection rate presents QPPs, closely associated with X-ray QPPs on the timescale of minutes \citep{Corchado-Albelo2024ApJ...965...16C, Corchado-Albelo2026ApJ..1000..221C}. However, given the highly dynamic nature of flares \citep{Ryan2025A&A...703L..12R}, the corresponding timescales may be much shorter than minutes; observations with a temporal resolution of minutes undoubtedly limit the diagnosis of the QPPs on shorter timescales (less than 1 min).

To answer the questions above, this study mainly takes advantage of the unprecedented high cadence observation, examining the estimated reconnection rate and how it relates to QPPs on timescales of seconds. Sections~\ref{sec:obs} and \ref{sec:res} present the observation and results, respectively. Section~\ref{sec:sum} gives the summary and discussion.

\section{Observations and data reduction} \label{sec:obs}
The flare (SOL2024-10-15T18:33 M2.1)\footnote{The Solar Orbiter spacecraft was located at a distance of 0.43 au from the Sun, $31^\circ$ east of the Sun-Earth line, thus there was a light travel time difference of 281 s compared to the Earth's observer. All times mentioned in this paper are based on the Coordinated Universal Time (UTC) at Earth.} studied here is one of the events recorded by the Solar Orbiter Observing Plan (SOOP), which is a series of ﬂare-optimized observing campaigns during two distinct perihelia intervals in March/April and October in 2024 (For details, see \citealt{Ryan2025SoPh..300..152R}). The flare was well captured by the Extreme Ultraviolet Imager’s High Resolution Imager ($\mathrm{EUI/HRI_{EUV}}$; \citealt{Rochus2020A&A...642A...8R, euidatarelease6}) and the Spectrometer/Telescope for Imaging X-rays (STIX; \citealt{Krucker2020A&A...642A..15K}) onboard the Solar Orbiter (SolO; \citealt{Muller2020A&A...642A...1M}). Moreover, the X-ray sensor of the Geostationary Operational Environmental Satellite (GOES), the Atmospheric Imaging Assembly (AIA; \citealt{Lemen2012SoPh..275...17L}), and the Helioseismic and
Magnetic Imager (HMI; \citealt{Scherrer2012SoPh..275..207S}) onboard the Solar Dynamics Observatory (SDO; \citealt{Pesnell2012SoPh..275....3P}) all covered the entire flare lifetime. Unfortunately, the Hard X-ray Imager (HXI; \citealt{Zhang2019RAA....19..160Z,Su2024SoPh..299..153S}) onboard the Advanced Space-based Solar Observatory (ASO-S; \citealt{Gan2023SoPh..298...68G}) had only a few minutes of effective observation in the early impulsive phase due to the subsequent orbital particles during this campaign.

The HMI records the full-disk vector magnetograms in a cadence of 720 s. The magnetogram taken at 18:34:36 is selected for analysis in this study.

The operation cycle of $\mathrm{EUI/HRI_{EUV}}$ consists of six short (0.04 s) and one long (2 s) exposure image, i.e., a long exposure cadence of 16 s and a short exposure cadence of 2 s (except when taking long exposure images), which significantly improves the cadence and minimizes the saturation effects \citep{Ryan2025SoPh..300..152R,French2025ApJ...995L..54F,Kerr2026NatAs..10..202K, Collier2026A&A...709A.185C,Hayes2026A&A...714A.397H}. The upper limit of the intensity value in the long exposure image is $\sim$45000 $\mathrm{DN\ s^{-1}}$, while this value for the short exposure image is effectively 50 times higher. The HRI and AIA imaging is shown in Appendix~\ref{sec:appendix_hri_aia}.

\section{Results} \label{sec:res}
\begin{figure}[ht!]
\includegraphics[width=0.5\textwidth]{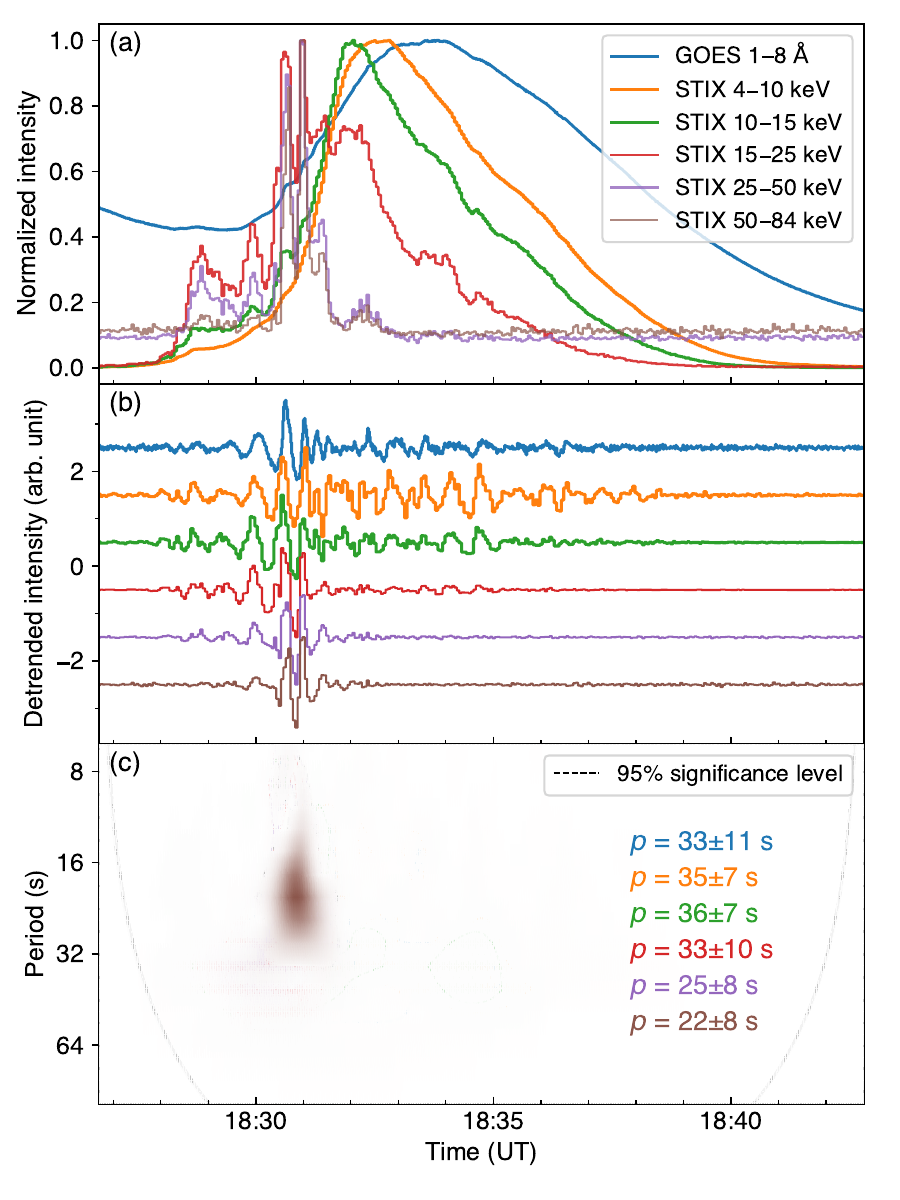}
\caption{(a) The normalized light curves. (b) The corresponding detrended intensities. (c) The superimposed diagram of wavelet spectra of all energy bands. The 95\% significance levels and the periods obtained from Gaussian fits are also shown.}
\label{fig_lc}
\end{figure}

Figure~\ref{fig_lc}a shows the normalized light curves of the GOES soft X-ray (SXR) to STIX HXR energy bands. The pulsations on these light curves are very significant and can even be identified in the GOES 1--8 $\mathrm{\AA}$ and STIX 4--10 keV SXRs. Figure~\ref{fig_lc}b shows the detrended intensities after using a Savitzky–Golay filter, following the method conducted by \citealt{Ashfield2026NatAs..10...54A}. A filtering window of 120 s with a polynomial order of 7 is chosen to remove low-frequency signals. The high-frequency oscillation signals across different energy bands exhibit a high degree of consistency, except during the post flare phase when the HXRs become undetectable. Using the wavelet analysis routine provided by \citealt{Torrence1998BAMS...79...61T}, the wavelet spectra of the detrended curves are presented as a separate diagram to better illustrate their comparisons, as shown in Figure~\ref{fig_lc}c. It is found that the emissions at all detected bands have an oscillation with a period of $\sim$22--36 s. The emissions in lower energy range tend to have a longer oscillation period according to the wavelet spectra.

\begin{figure}[ht!]
\includegraphics[width=0.48\textwidth]{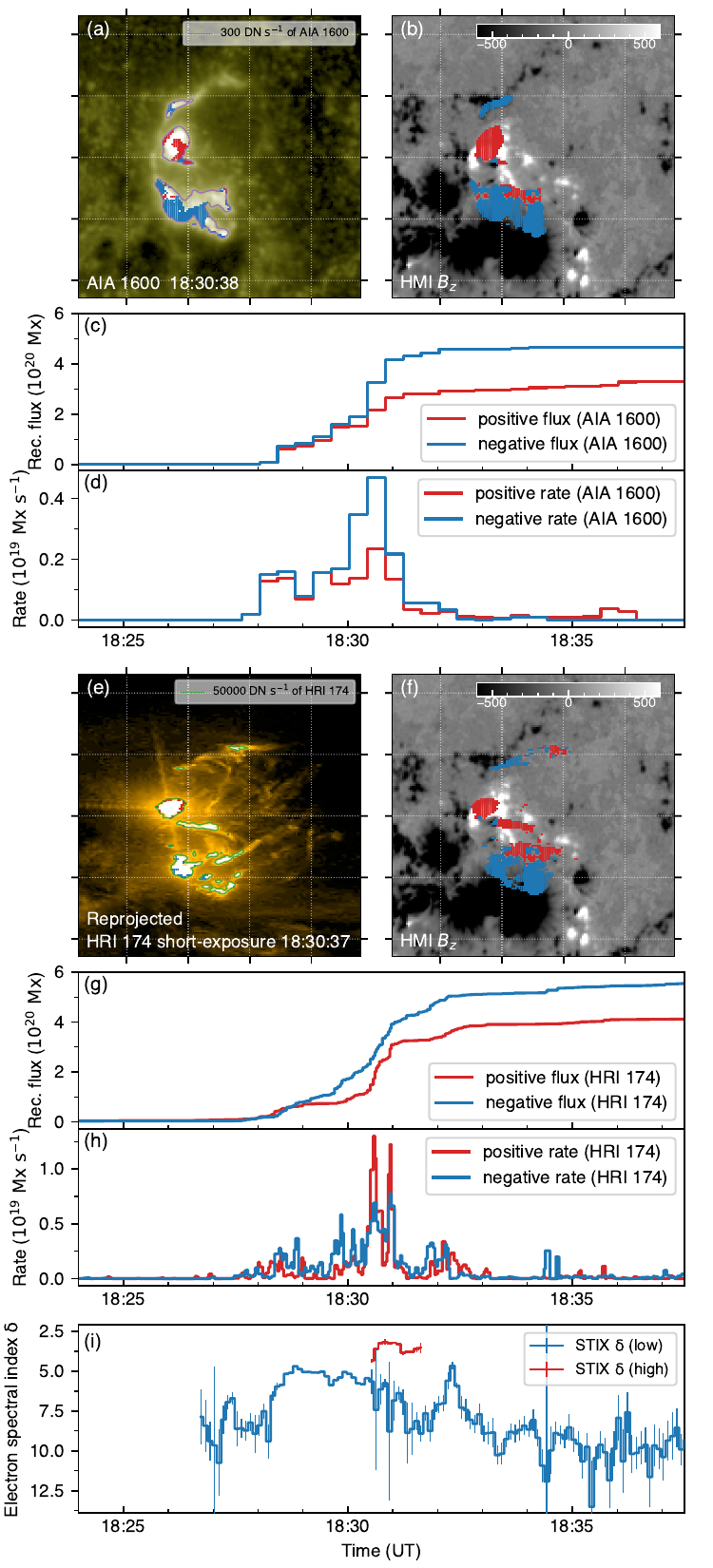}
\caption{ (a) The red (positive) and blue (negative) regions in AIA 1600 $\mathrm{\AA}$ image represent the newly brightened ribbons relative to the previous moment (24 s ago). The contours of 300 $\mathrm{DN\ s^{-1}}$ are also outlined. (b) The red and blue regions in HMI $B_z$ magnetogram represent all the ribbons identified as of 18:30:38. (c)--(d) The estimated reconnection fluxes and rates. (e)--(h) The results for HRI 174 $\mathrm{\AA}$. (i) The temporal evolution of the nonthermal electron spectral index derived from STIX X-ray spectra.}
\label{fig_rec_rate}
\end{figure}

By combining the high cadence imaging of the flare ribbons with the photospheric magnetogram, we estimate the global reconnection rate. Figure~\ref{fig_rec_rate} illustrates the derivation of the rates using two sets of image data (panels a--d: AIA 1600 $\mathrm{\AA}$; panels e--h: HRI 174 $\mathrm{\AA}$). In order to identify EUV/UV flare ribbons, a reasonable intensity threshold is needed. It is selected as 300 $\mathrm{DN\ s^{-1}}$ for AIA 1600 $\mathrm{\AA}$ and 50000 $\mathrm{DN\ s^{-1}}$ for HRI 174 $\mathrm{\AA}$. Figure~\ref{fig_rec_rate}a shows the bright ribbons seen in the AIA 1600 $\mathrm{\AA}$ image at 18:30:38, as outlined by the purple contours. The red (positive) and blue (negative) regions in Figure~\ref{fig_rec_rate}a represent the newly brightened ribbons relative to the previous moment (24 s ago), while those in Figure~\ref{fig_rec_rate}b represent all the ribbons identified as of 18:30:38. Note that only the newly brightened ribbons at each moment contribute to the net increase in magnetic flux. The estimated reconnection flux and its derivative (the rate of change) are then plotted in Figure~\ref{fig_rec_rate}c and d, respectively. It is interesting that the brightest kernels in the HRI 174 $\mathrm{\AA}$ image (Figure~\ref{fig_rec_rate}e) are co-spatial with the ribbons in the AIA 1600 $\mathrm{\AA}$ image (Figure~\ref{fig_rec_rate}a) during the impulsive phase, indicating that the bright kernels in the HRI 174 $\mathrm{\AA}$ short exposure images can be regarded as an approximation of the flare ribbons (For details, see the Appendix \ref{sec:appendix_ribbon}). Similarly to Figure~\ref{fig_rec_rate}a--d, Figure~\ref{fig_rec_rate}e--h show the results derived from the HRI 174 $\mathrm{\AA}$ data. 

The calculated positive flux is smaller than the negative flux, because there is a remote brightening area in a far positive polarity, which is outside the field-of-view shown here. Thus, we mainly use the negative flux to characterize the reconnection process. In contrast to the 24 s cadence of AIA 1600 $\mathrm{\AA}$ data, the 2 s cadence of HRI 174 $\mathrm{\AA}$ data reveals the pulsations of the reconnection rates on the time scale of seconds. Note that the flare ribbons determined through the HRI 174 $\mathrm{\AA}$ images are inevitably mixed with coronal structures. However, most coronal structures are located above the weak magnetic fields, which minimizes their contributions to the calculation of magnetic flux. Moreover, the different thresholds used for determining the flare ribbons will affect the results of magnetic flux. In order to justify the reliability of our results, we use two additional thresholds (40000 \& 60000) and find the robustness of the pulsations in the reconnection rate (see the Appendix~\ref{sec:appendix_rec}). 

The pulsations display a significant oscillation period of $\sim$25$\pm$11 s, highly consistent with the X-ray QPPs above (see the Appendix~\ref{sec:appendix_wavelet}). This consistency suggests that quasiperiodic reconnection is likely the cause of the observed QPPs. The correlation coefficients between the reconnection rate and the HXR/SXR emissions of different energy bands are also calculated (see the Appendix~\ref{sec:appendix_cc}).

Figure~\ref{fig_rec_rate}i plots the temporal evolution of the nonthermal electron spectral index derived from STIX X-ray spectra, including both the low and high indices of the double power-law distribution (For details of spectral fits, see Appendix~\ref{sec:appendix_stix}). In general, as the reconnection rate increases, the spectral index (low) becomes more hard during the impulsive phase, except when the high index is introduced. The spectral index (high) is rather hard during the HXR peak time interval (18:30--18:32), suggesting that electrons are probably efficiently accelerated when the reconnection rate is increased. 

\section{Summary and Discussion}  \label{sec:sum}
Taking advantage of flare-optimized SolO and Earth's viewpoint observations, the remarkable finding is that the global reconnection rate and the QPP have a similar oscillation period of $\sim$25$\pm$11 s. This correlation provides strong evidence for magnetic reconnection that quasiperiodically accelerates electrons and thus produces the observed QPPs.

Although recent observations have found that QPP signatures in the reconnection rate are likely associated with X-ray QPP on a time scale of minutes \citep{Corchado-Albelo2024ApJ...965...16C, Corchado-Albelo2026ApJ..1000..221C}, the unprecedented high cadence observation in this study further confirms this relationship on a time scale of seconds, providing new insights into QPP studies. Higher quality observation of the flare ribbon will significantly improve the accuracy of the estimate of the reconnection rate, which is promising to reveal more details on the reconnection process. A recent data-inspired simulation work by \citealt{Rempel2026ApJ..1013....1R} demonstrates that variations on sub-second scales do exist in many different observables (photospheric magnetic field and velocity, GOES emission, reconnection rate derived from flare ribbon propagation), where the oscillation period of reconnection rate is about 10--20 s, which is also found to be closely linked to total coronal energy release.

Theoretically, the magnetic reconnection may be spontaneous or modulated by external waves. In this event, multiple hot flare loops are shown during the impulsive phase (Figure~\ref{fig_appendix_hri_aia} \& Figure~\ref{fig_appendix_hxi}b), making it difficult to explain that the single period of the reconnection rate is modulated by multiple oscillating loops with different lengths. Alternatively, it is highly likely to be a spontaneous magnetic relaxation process, known as oscillatory reconnection \citep{Craig1991ApJ...371L..41C,McLaughlin2009A&A...493..227M,Murray2009A&A...494..329M,Thurgood2017ApJ...844....2T,Karampelas2022ApJ...925..195K,Schiavo2025ApJ...993..239S}, through which free magnetic energy is dissipated. When the reconnection rate is enhanced, the electrons are accelerated more efficiently (See \citealt{Drake2025SSRv..221...27D}, and references therein) and then injected into the footpoints, producing the HXR QPPs with the same period as the reconnection rate. Meanwhile, the evaporated hot plasmas generate the SXR QPPs in the loops. It is also interesting that SXR QPPs are still present in the reconnection loop-top source (e.g., Figure~\ref{fig_appendix_hri_aia}b) when HXRs gradually become undetectable (Figure~\ref{fig_lc}b), indicating that the reconnection process is continuous but without the strong acceleration of electrons at this stage.

\begin{acknowledgements}
This work is supported by the National Natural Science Foundation of China under grants 1260030348 and 12525305 and Fundamental Research Funds for the Central Universities under grant KG202506. F. Shi is also supported by the Postdoctoral Fellowship Program of CPSF under Grant Number GZC20261724. The numerical calculation was done on the computing facilities in High Performance Computing Center of Nanjing University. Solar Orbiter is a space mission of international collaboration between ESA and NASA, operated by ESA. The STIX instrument is an international collaboration between Switzerland, Poland, France, Czech Republic, Germany, Austria, Ireland, and Italy. The EUI instrument was built by CSL, IAS, MPS, MSSL/UCL, PMOD/WRC, ROB and LCF/IO with funding from the Belgian Federal Science Policy Office (BELSPO/PRODEX PEA 4000112292 and 4000134088); the Centre National d’Etudes Spatiales (CNES); the UK Space Agency (UKSA); the Bundesministerium für Wirtschaft und Energie (BMWi) through the Deutsches Zentrum für Luftund Raumfahrt (DLR); and the Swiss Space Office (SSO). SDO is a mission for NASA’s Living With a Star Program. ASO-S mission is supported by the Strategic Priority Research Program on Space Science, the Chinese Academy of Sciences, Grant No. XDA15320000.
\end{acknowledgements}

%
\bibliographystyle{aa} 
\bibliography{ref} 


\begin{appendix}
\nolinenumbers 




\twocolumn
\section{HRI and AIA imaging}  \label{sec:appendix_hri_aia}
\begin{figure}[ht!]
\includegraphics[width=0.47\textwidth]{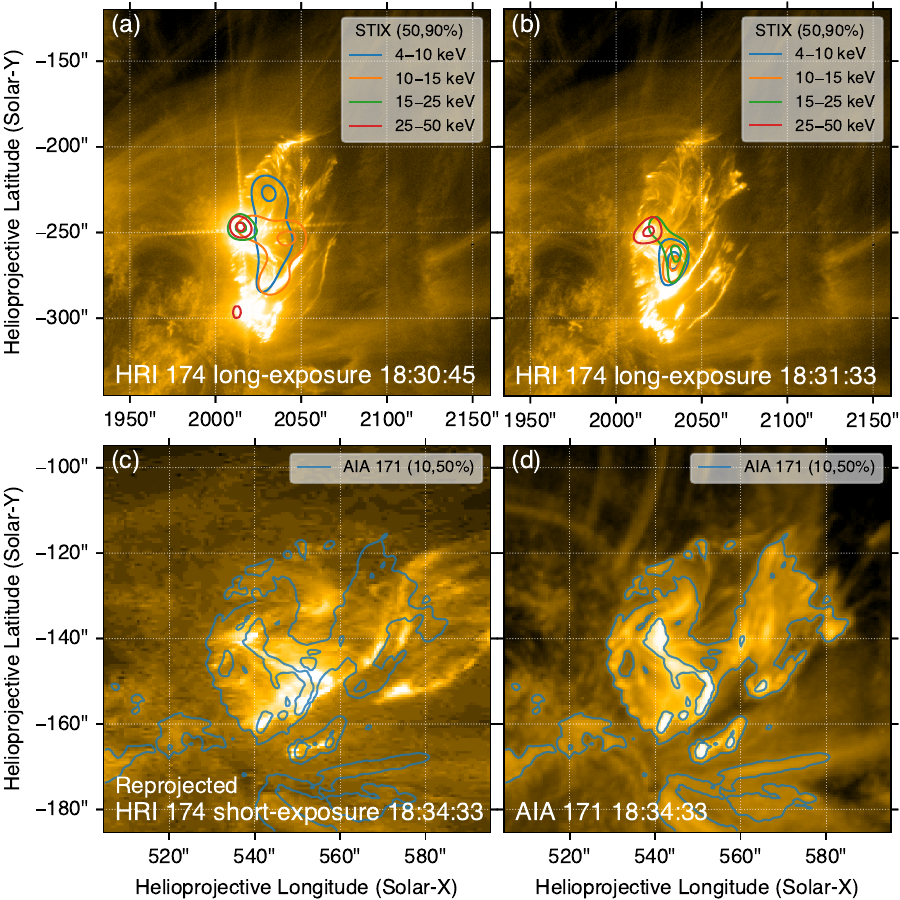}
\caption{ (a)--(b) The original HRI 174 $\mathrm{\AA}$ long exposure images taken from SolO's viewpoint and the overlaid STIX contours. (c) The reprojected HRI 174 $\mathrm{\AA}$ short exposure image and the overlaid AIA 171 $\mathrm{\AA}$ contours. (d) AIA 171 $\mathrm{\AA}$ image and its contours. } \label{fig_appendix_hri_aia} 
\end{figure}

Figure~\ref{fig_appendix_hri_aia}a--b show the original HRI 174 $\mathrm{\AA}$ long exposure images taken from SolO's viewpoint, with the contours of STIX imaging superimposed (For details of imaging and STIX data, see the Appendix \ref{sec:appendix_stix}). Despite the saturation of bright pixels, large-scale structures are still clearly visible. The HXR footpoint sources, SXR hot flare loops, and the HXR/SXR looptop sources are all presented. The STIX imaging was manually shifted to align with the EUV image due to imprecise pointing of the instrument during this flare. Additionally, the HXI imaging further confirms the footpoint sources from Earth's viewpoint (see Appendix~\ref{sec:appendix_hxi}). In order to leverage the observations from Earth's viewpoint, the HRI 174 $\mathrm{\AA}$ images are also reprojected to the AIA's viewpoint using the SunPy routine \citep{SunPy2020ApJ...890...68S}, as shown in Figure~\ref{fig_appendix_hri_aia}c--d. The lower atmospheric features in the reprojected HRI short exposure image align well with those in the AIA 171 $\mathrm{\AA}$ image after manual shifts, as outlined by the blue contours. The HRI and AIA image sequences are derotated to 18:34:33, to align with the HMI $B_z$ magnetogram.

\section{STIX imaging and spectral fit}  \label{sec:appendix_stix}
\begin{figure}[ht!]
\includegraphics[width=0.5\textwidth]{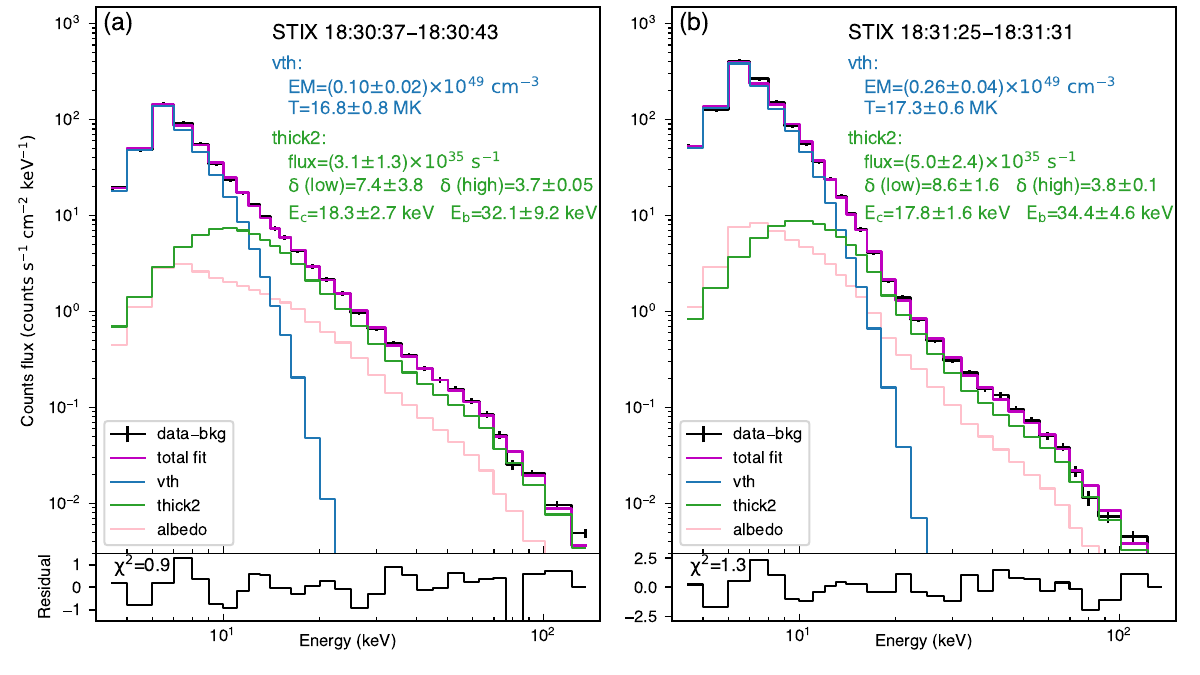}
\caption{ (a)--(b) Two samples of the STIX spectral fits. The fitted parameters are also given.}
\label{fig_appendix_stix}
\end{figure}

The STIX data used for imaging, spectral fit, and time series in this study are compressed pixel data (cpd) with a cadence of 3 s. The imaging algorithm is the maximum entropy method (MEM\_GE; \citealt{Massa2023SoPh..298..114M}). Currently, 24 out of 30 STIX subcollimators are sufficiently calibrated for imaging, i.e., excluding two sets of finest subcollimators. The integration times of the STIX imaging in Figure~\ref{fig_appendix_hri_aia}a--b correspond to that of Figure~\ref{fig_appendix_stix}a--b.

Figure~\ref{fig_appendix_stix}a--b plot two fitted samples of the 6 s integrated spectra during the HXR peak time interval. The model of fitting the STIX spectra is adopted as a thermal bremsstrahlung (“vth”) plus a nonthermal thick-target power-law (“thick2”) component, plus an isotropic albedo correction. The derived emission measure (EM), temperature ($T$), electron flux, nonthermal electron spectral index ($\delta_\mathrm{low}$ \& $\delta_\mathrm{high}$), break energy ($E_\mathrm{b}$) of the double power-law, and low-energy cutoff ($E_\mathrm{c}$) are given. The residuals are shown at the bottom, with a good reduced $\chi^2$. Although the observed X-ray spectra can also be fitted with the model of double thermal components plus a single power-law component, the derived nonthermal parameters cannot be well constrained due to very large uncertainties. The phenomenon that the spectral index of the high-energy part is smaller than that of the low-energy part is not common (e.g., \citealt{Warmuth2009ApJ...699..917W}), which is likely a signature of extremely strong acceleration of electrons.


\section{HXI imaging}  \label{sec:appendix_hxi}
\begin{figure}[ht!]
\includegraphics[width=0.5\textwidth]{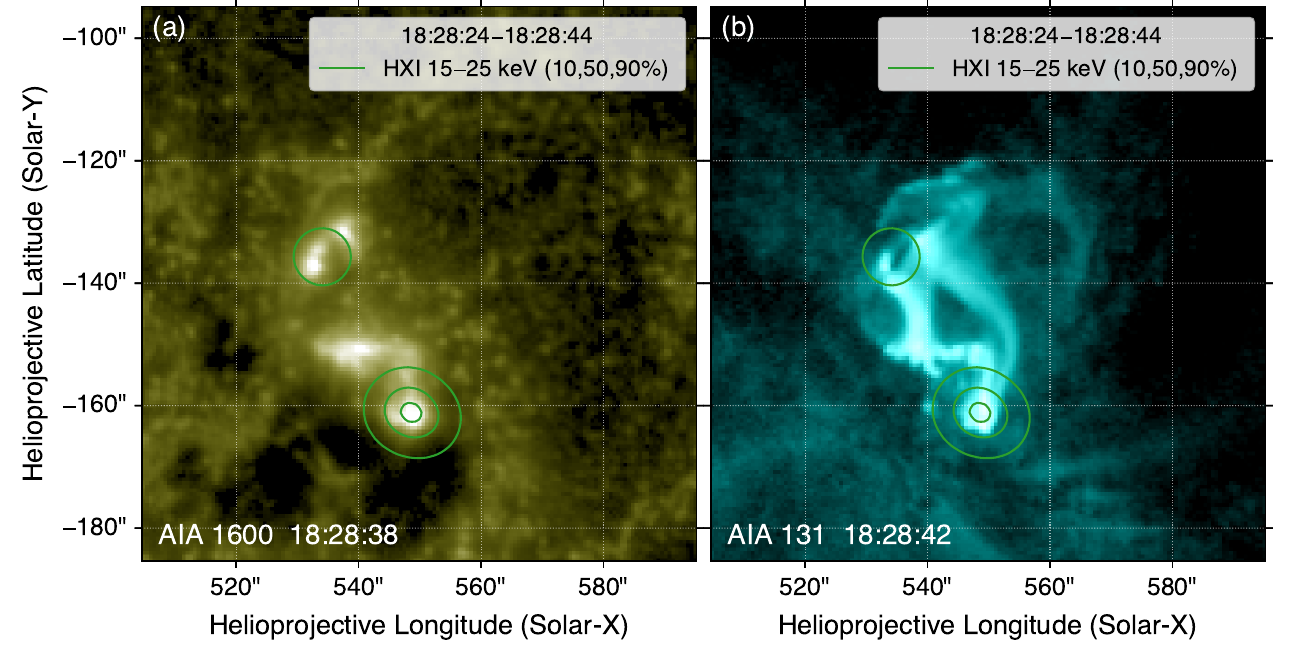}
\caption{ (a)--(b) The AIA 1600 $\mathrm{\AA}$ and 131 $\mathrm{\AA}$ image, respectively. The contours of the HXI imaging are overlaid.}
\label{fig_appendix_hxi}
\end{figure}

The HXI had only a few minutes of effective observation in the early impulsive phase. Figure~\ref{fig_appendix_hxi}a--b show the AIA 1600 $\mathrm{\AA}$ and 131 $\mathrm{\AA}$ images overlaid by the HXI 15-25 keV sources taken at 18:28. The HXI image is reconstructed by the HXI\_Clean method (HXI pattern-based Clean algorithm) using the detectors from D19 to D91, since the fine grids (i.e., D1--D18) still need to be carefully calibrated.

\section{Comparison of AIA 1600 $\mathrm{\AA}$ and HRI 174 $\mathrm{\AA}$ brightenings} \label{sec:appendix_ribbon}
\begin{figure}[ht!]
\includegraphics[width=0.47\textwidth]{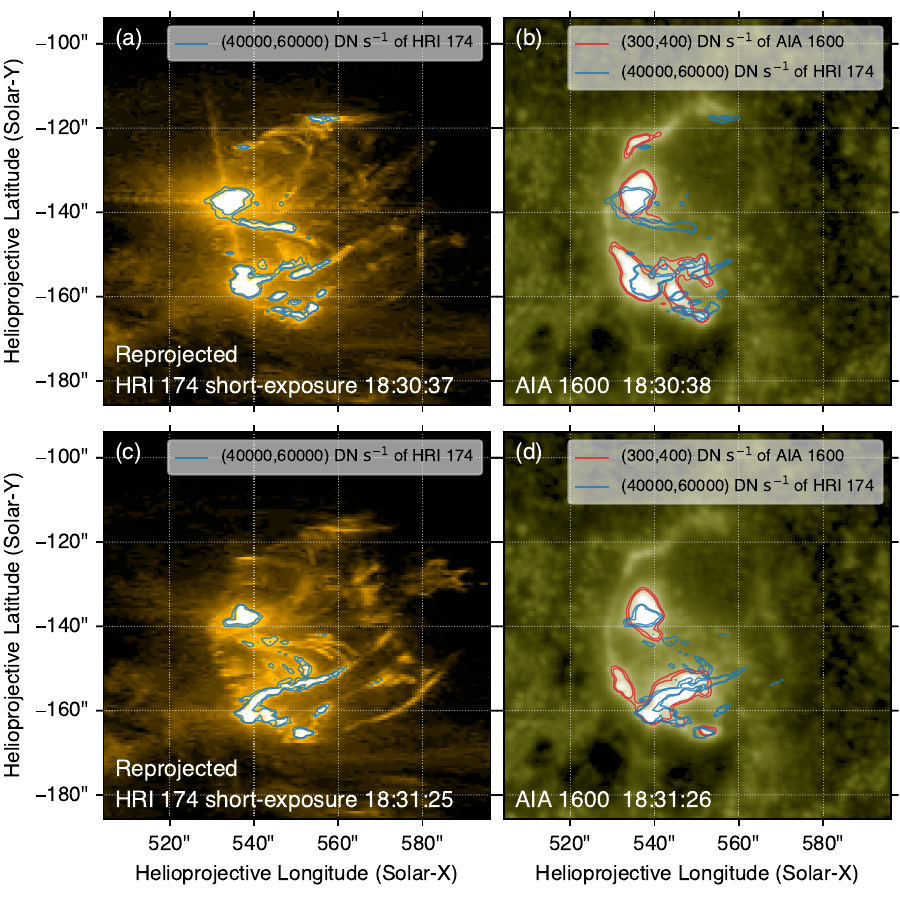}
\caption{(a) Reprojected HRI 174 $\mathrm{\AA}$ short exposure image at 18:30. (b) AIA 1600 $\mathrm{\AA}$ image taken at 18:30. (c)--(d) HRI and AIA images at 18:31. Their contours are also overlaid.}
\label{fig_appendix_ribbon}
\end{figure}

The brightened regions in the AIA 1600 $\mathrm{\AA}$ image are widely regarded as good indications of flare ribbons during the flare. By contrast, HRI 174 $\mathrm{\AA}$ is not a dedicated channel for observing the ribbons, because the HRI 174 $\mathrm{\AA}$ long-exposure imaging mainly records the emissions from the plasmas with a characteristic temperature of $\sim$1 MK. However, it is found that flare-optimised HRI 174 $\mathrm{\AA}$ short-exposure imaging has the capability to diagnose the brightest kernels during the impulsive phase \citep{Ryan2025SoPh..300..152R,French2025ApJ...995L..54F,Kerr2026NatAs..10..202K,Collier2026A&A...709A.185C}, and the spatially integrated short exposure emission shows a co-temporal evolution with the HXR emission \citep{Hayes2026A&A...714A.397H}. Figure~\ref{fig_appendix_ribbon} shows the comparison of brightened regions in the AIA 1600 $\mathrm{\AA}$ and HRI 174 $\mathrm{\AA}$ images at two distinct moments. The brightest kernels in HRI images are co-spatial with ribbons in AIA images, making it possible to consider the brightened regions in HRI images as an approximation of real ribbons, thereby further estimating the reconnection flux and rate.

\section{Robustness of pulsations of reconnection rates} \label{sec:appendix_rec}
\begin{figure}[ht!]
\includegraphics[width=0.5\textwidth]{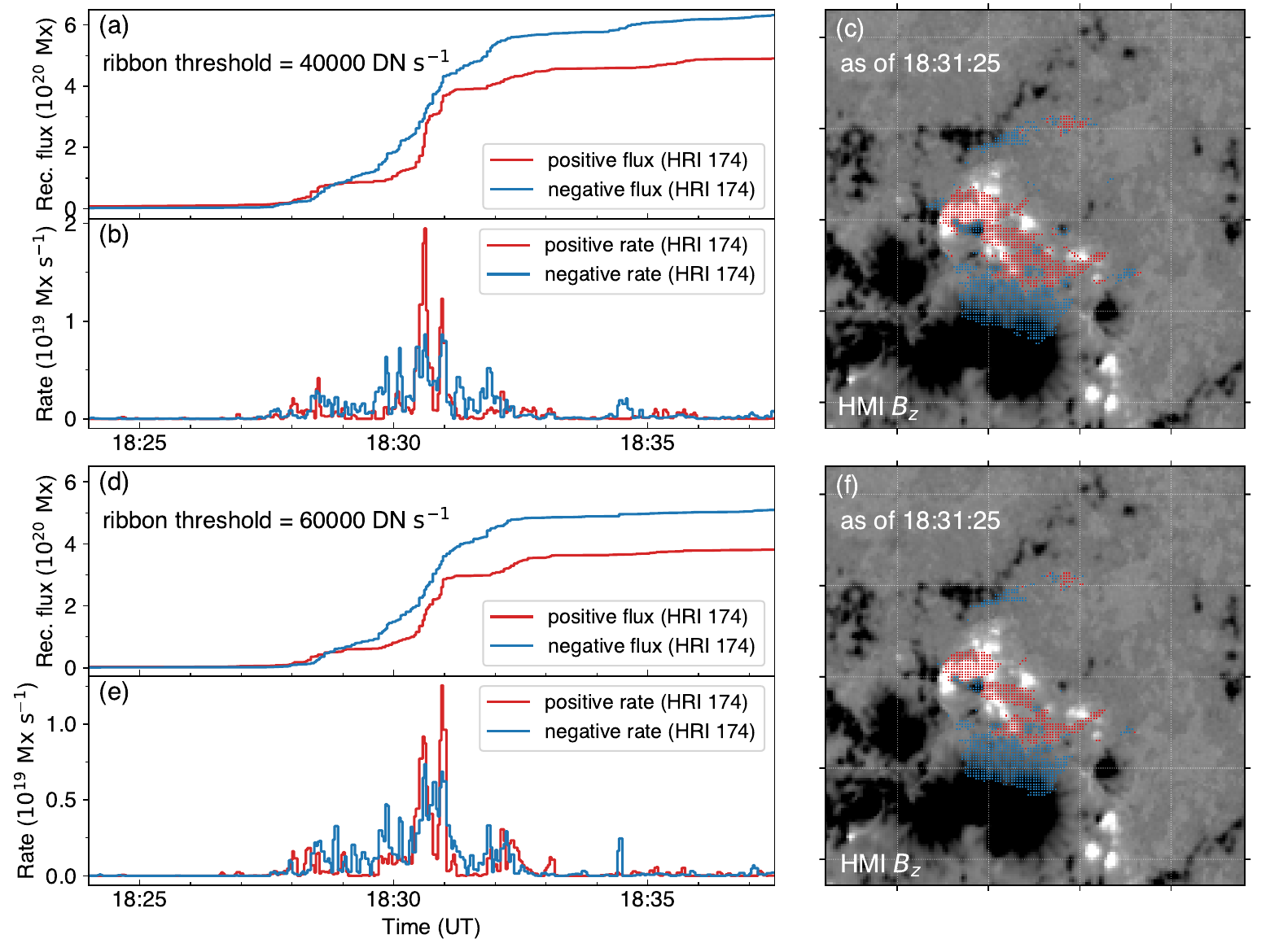}
\caption{(a)--(c) The reconnection fluxes, rates, and HMI $B_z$ magnetogram, respectively, when the intensity threshold of flare ribbon is set as 40000 $\mathrm{DN\ s^{-1}}$. The red and
blue pixels represent all areas involved in the reconnection process. (d)--(f) The results for a threshold of 60000 $\mathrm{DN\ s^{-1}}$.}
\label{fig_appendix_rate}
\end{figure}

Based on the current observation, it is impossible to completely separate the ribbon and non-ribbon pixels in the HRI 174 $\mathrm{\AA}$ images. Figure~\ref{fig_appendix_rate} shows the reconnection fluxes and rates under the additional two intensity thresholds and the corresponding brightened flare ribbon areas on the HMI $B_z$ magnetogram as of 18:31:25. Although the absolute flux and rate decrease with increasing threshold, the pulsations in the rate remain unchanged.

\section{Wavelet spectrum of detrended reconnection rate}  \label{sec:appendix_wavelet}
\begin{figure}[ht!]
\includegraphics[width=0.47\textwidth]{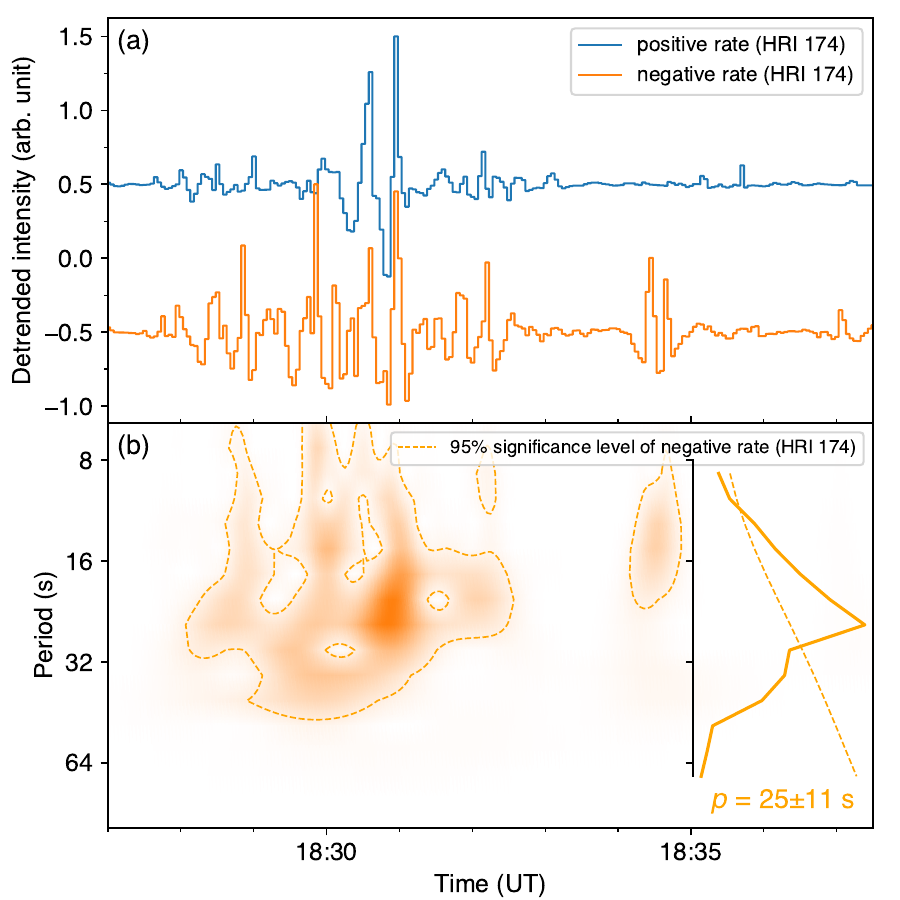}
\caption{ (a) The detrended reconnection rates. (c) The wavelet spectrum of the detrended reconnection rate and its 95\% significance level. The period derived from the global power spectrum is also given.} 
\label{fig_appendix_wavelet}
\end{figure}

In order to show the period of the pulsations, the reconnection rate is interpolated to an uniform 3 s. Figure~\ref{fig_appendix_wavelet}a shows the detrended reconnection rates using the same filter described above. Figure~\ref{fig_appendix_wavelet}b shows the wavelet spectrum of the detrended reconnection rate and its 95\% significance level. The global power spectrum displays an oscillation period of $\sim$25$\pm$11 s.

\section{Correlation between reconnection rate and HXR/SXR emissions}  \label{sec:appendix_cc}
\begin{figure}[ht!]
\includegraphics[width=0.47\textwidth]{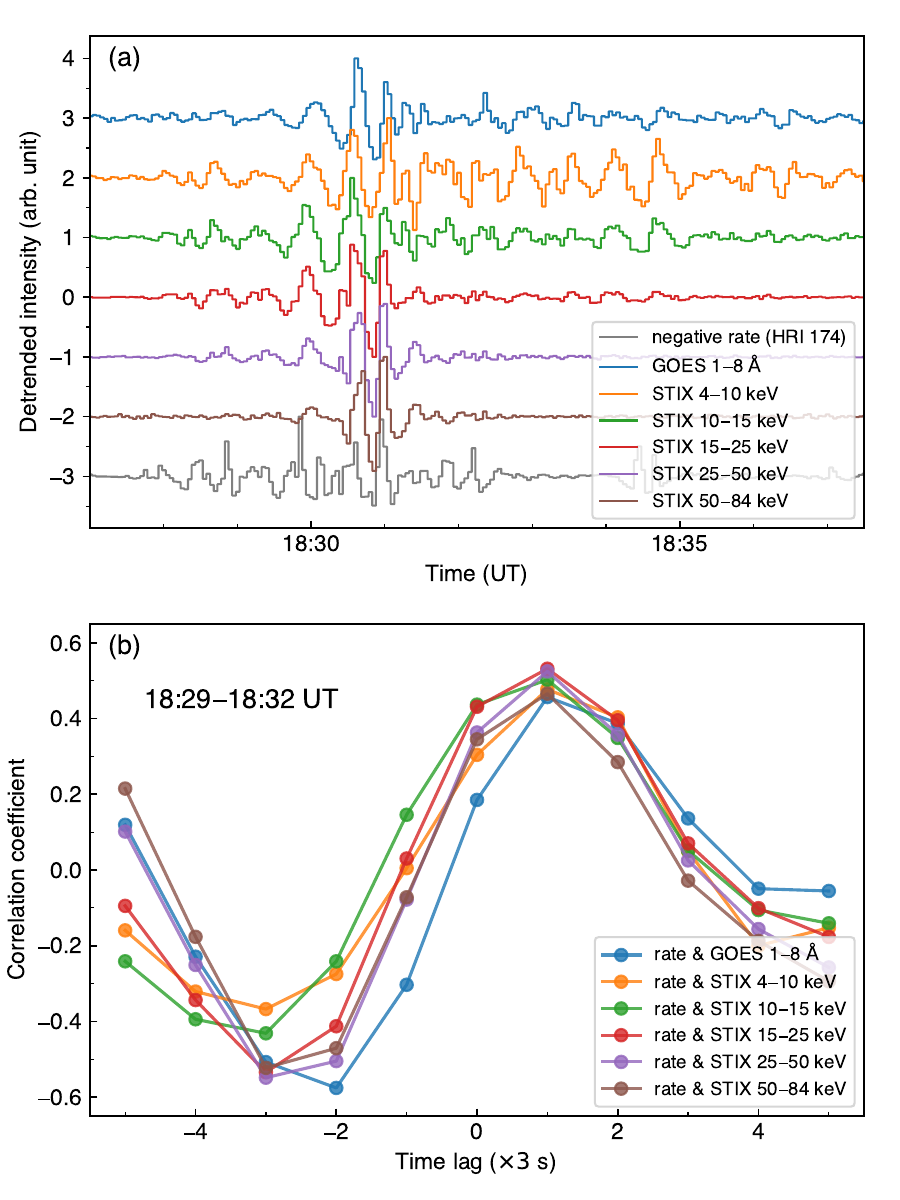}
\caption{(a) The detrended reconnection rate and HXR/SXR emissions in an uniform temporal resolution of 3 s. (b) Cross-correlation diagram between detrended reconnection rate and HXR/SXR. Positive and negative lags are defined as the reconnection rate preceding and following the HXR/SXR, respectively.}
\label{fig_appendix_cc}
\end{figure}

Figure~\ref{fig_appendix_cc}a plots the detrended reconnection rate and HXR/SXR emissions (interpolated to a uniform 3 s). Figure~\ref{fig_appendix_cc}b presents the cross-correlation between the reconnection rate and HXR/SXR during the time period of 18:29--18:32. Positive and negative lags are defined as the reconnection rate preceding and following the HXR/SXR, respectively. When the time lag is 3 s, the correlation reaches its maximum, indicating that the peak of the reconnection rate slightly precedes that of SXR/HXR. This phenomenon is consistent with previous studies \citep{Miklenic2007A&A...461..697M,Veronig2015SoPh..290.2923V,Cannon2023ApJ...950..144C,Corchado-Albelo2024ApJ...965...16C}, which remains an open question about why there is a delay in time for the HXR peak (See discussions of \citealt{Miklenic2007A&A...461..697M,Warmuth2009A&A...494..677W,Cannon2023ApJ...950..144C, Corchado-Albelo2024ApJ...965...16C}). Interestingly, the 3 s delay here is almost the shortest in the literature.

\end{appendix}
\end{document}